\documentclass[american]{iopjournal}
\usepackage[T1]{fontenc}
\usepackage[utf8]{inputenc}
\usepackage{mathtools}
\usepackage{dsfont}
\usepackage{amsmath}
\usepackage{amssymb}
\usepackage{graphicx}
\usepackage[numbers]{natbib}

\makeatletter

\providecommand{\tabularnewline}{\\}

\let\maketitle\relax
\def\@title{}

\usepackage{ragged2e}
\AtBeginDocument{\justifying}

\usepackage{etoolbox}
\appto\abstract{\justifying}

\usepackage{mleftright}
\mleftright

\makeatother

\usepackage{babel}
\begin{document}
\title{Nonlinear dynamics of 2D, PV-conserving fluid ITG with parallel coupling}
\author{G. Paramasivam\orcid{0000-0002-7700-2675} and Ö. D. Gürcan\orcid{0000-0002-2278-1544}}
\maketitle

\affil{Laboratoire de Physique des Plasmas, CNRS, Ecole Polytechnique, Sorbonne
Université, Université Paris-Saclay, Observatoire de Paris, F-91120
Palaiseau, France}

\email{giridharan.paramasivam@lpp.polytechnique.fr}

\begin{abstract}
A two-dimensional, three-component (2D3C) fluid ITG model, which retains
the standard diamagnetic nonlinearity that admits zonal flow destabilization
and the FLR nonlinearity in the pressure equation that allows potential
vorticity conservation, is proposed. It exhibits a bifurcation in
nonlinear simulations between a zonal-flow-dominated state and a high-transport
state characterized by streamers and turbulent eddies. In addition,
unlike its pure 2D (i.e., $k_{\parallel}=0$) counterpart, the 2D3C
model can saturate in the high-transport regime without large-scale
dissipation, provided enough perpendicular wavenumbers below the selected
parallel wavenumber are included by considering a sufficiently large
box size. Overall, this points towards a picture of finite $k_{\parallel}$
acting as an effective large-scale dissipation, similar to what happens
in dissipative drift-wave turbulence. A detailed study of energy transfer
shows that it is the transfer of internal energy from large-scale
pressure fluctuations to parallel and total drift-wave energies, which
are then transferred to small scales to be dissipated, that allows
this saturation.
\end{abstract}

\section{Introduction}

In low-$\beta$ tokamaks, the hot core plasmas provide ion temperature
gradients that act as the free energy source for ion-gyroradius-scaled
instabilities~\citep{Horton_1981,Horton_1999} which generate ion-gyroradius-scaled
turbulent fluctuations responsible for turbulent heat transport~\citep{Garbet_2004}.

There are two basic mechanisms for the ion temperature gradient to
generate an instability. The slab branch mainly involves the parallel
ion acoustic mode driven unstable by the temperature gradient~\citep{Rudakov_1961,Coppi_1967},
whereas the toroidal branch is a collisionless instability analogous
to the Rayleigh-Bénard instability with the magnetic curvature playing
the role of gravity~\citep{Horton_1981}.

Hence, the ion temperature gradient driven (ITG) mode has been one
of the most studied topics in the theory of fusion plasmas. Studies
range from full-$f$, flux-driven gyrokinetics~\citep{Grandgirard_2008,Sarazin_2011,Dif-Pradalier_2017}
to quasilinear models~\citep{Staebler_2024,Bourdelle_2007,Staebler_2016}
and to minimal 2D fluid models~\citep{Hamaguchi_1990,Hamaguchi_1992,Anderson_2002}
that are used mainly for studying the interplay between turbulence
and zonal flows, which are radially sheared poloidal flows that both
are driven by and suppress microturbulence, and hence turbulent transport~\citep{Diamond_2005,Gurcan_2015}.

Generally, a linear instability analysis can be used to obtain the
critical temperature gradient, at which the instability kicks in.
However, in the presence of zonal flows that can suppress turbulent
transport, exceeding the critical gradient is not sufficient to drive
turbulent transport. Instead just above the critical gradient, the
energy that is produced by the instability ends up in zonal flows
resulting in an intermediate zonal-flow-dominated regime~\citep{Dimits_2000,Diamond_2005}.
A high-transport state is achieved only when the system crosses a
second threshold that can be formulated as an upshift in the critical
gradient, called the `Dimits shift’. Therefore, even a minimal model
of ITG that is intended to be used to study the interplay with zonal
flows should capture this upshift in the critical gradient and the
subsequent bifurcation.

It is reported in previous studies that the diamagnetic nonlinearity~\citep{Horton_1980,Brizard_1992,Horton_1992,Smolyakov_1998}
and the corresponding diamagnetic stress tend to oppose the steepening
effect of the $\mathrm{E}\times\mathrm{B}$ Reynolds stress, effectively
relaxing the zonal flow drive~\citep{Ivanov_2020}. In fact, the
diamagnetic stress can be comparable to or larger than the $\mathrm{E}\times\mathrm{B}$
Reynolds stress~\citep{Smolyakov_2000,Madsen_2017,Sarazin_2021,Dif-Pradalier_2022}
for certain parameter regimes and it is therefore important to retain
the diamagnetic nonlinearity for zonal flow destabilization. Furthermore,
some of the models that are generally used for 2D fluid ITG~\citep{Lee_1986,Nordman_1989,Hamaguchi_1990}
do not retain the diamagnetic nonlinearity, and the older studies
that do fail to modify the adiabatic electron response properly, which
is necessary for proper zonal flow physics~\citep{Dorland_1993,Hammett_1993}.

In contrast, the 2D models that retain the diamagnetic nonlinearity
result in a blow-up for values of temperature gradients that are beyond
the nonlinear critical threshold~\citep{Ivanov_2020}. This occurs
because the 2D model in the high-transport regime results in an inverse
cascade of energy that leads to the formation of box-sized condensates.
A 3D model that introduces parallel dynamics through an ion parallel
momentum equation does not have this issue~\citep{Ivanov_2022}.
In particular, small-scale slab-ITG (sITG) modes, partly driven by
the gradients of large-scale 2D toroidal-ITG (tITG) modes, can nonlinearly
transfer energy from large scales to small scales, effectively playing
the role of large-scale thermal diffusion~\citep{Ivanov_2022}. This
effective large-scale thermal diffusion, together with a negative
turbulent viscosity contribution from the sITG modes in the zonal
flow equation, makes the standard 3D ITG system~\citep{Ivanov_2022},
which does not contain finite-Larmor-radius (FLR) terms in the pressure
equation, favor the zonal-flow-dominated state. This system enters
the high-transport regime only if the 3D physics is artificially restricted
by the parallel box size ($L_{\parallel}$) being small (close to
2D) or by the parallel resolution being low (implying $k_{\parallel,\mathrm{max}}$
is too small).

In our previous work~\citep{Paramasivam_2026}, we showed that the
high-transport regime of ITG turbulence can be made to saturate using
hypoviscosity in 2D. We also showed that by reintroducing the lowest
order FLR terms in the pressure equation, it was possible to recover
potential vorticity (PV) conservation in ITG. Here we propose a two-dimensional,
three-component (2D3C) fluid system that can saturate in the high-transport,
turbulent regime without the cost of a full 3D simulation or the use
of an ad hoc hypoviscosity term. Instead, we consider a single parallel
wavenumber that we choose based on linear analysis.

This allows the parallel ion velocity equation to couple to the pressure
and therefore the electrostatic potential equations through this single
parallel wavenumber. This also helps us understand the transition
from 2D to 3D, since the 3D system can be thought of as an intricately
connected collection of 2D3C systems~\citep{Biferale_2017}. Following
fluid turbulence terminology, we use the three-component (3C) label,
rather than three-field, since the 2D perpendicular flow at this order
follows from the electrostatic potential $\phi$ and ion pressure
$P$, and including the parallel velocity moment $v_{\parallel}$
gives us all three components of the ion fluid velocity on a 2D grid.

In nonlinear simulations of this 2D3C model, a detailed analysis of
the spectral energy budget reveals that the saturation in the high-transport
regime is facilitated by energy transfer between the fields mediated
by the finite-$k_{\parallel}$ coupling. In particular, the internal
energy at large-scale pressure fluctuations is transferred to parallel
energy and drift-wave total energy, which is subsequently transferred
nonlinearly to small scales, where it is dissipated by hyperviscosity,
preventing the formation of box-sized condensates. Thus, finite-$k_{\parallel}$
coupling acts as an effective large-scale dissipation/friction, provided
the perpendicular box is sufficiently large to include enough small
perpendicular wavenumbers below the selected parallel wavenumber.

In this work, we study a 2D3C fluid ITG model that qualitatively retains
the zonal flow physics of ITG turbulence. We first describe the 2D3C
model that is used in section~\ref{sec:2D3C-Fluid-ITG}. We study
the growth rate and mixing length estimate in section~\ref{sec:Linear-analysis}
to determine an appropriate $k_{\parallel}$ for nonlinear simulations.
We look at the saturation properties and the spectrum of the 2D3C
system in section~\ref{sec:Nonlinear-simulations}. In subsection~\ref{subsec:Bifurcation},
we show bifurcation in our 2D system with a single $k_{\parallel}$.
Additionally, in subsection~\ref{subsec:Inter-field-transfer}, we
discuss an inter-field energy transfer pathway due to parallel coupling
for saturation that supports the preexisting picture of small-scale
sITG modes nonlinearly transferring energy from large scales to small
scales, thereby effectively damping large scales~\citep{Ivanov_2022}.
Furthermore, we discuss the importance of having low wavenumbers in
the dynamics of the system for saturation in the high-transport state
in subsection~\ref{subsec:Effect-of-box-size}. Finally, we conclude
in section~\ref{sec:Conclusion} with some takeaways of the study
together with possible follow ups to the work in this paper.

\section{Fluid ITG system with parallel velocity}\label{sec:2D3C-Fluid-ITG}

The 2D fluid models without large scale friction do not naturally
saturate because of the formation of box-sized condensates. One possible
way to get such systems to saturate without using hypoviscosity is
to make them weakly three dimensional~\citep{Celani_2010,Benavides_2017,Biferale_2017}
by introducing a single parallel mode, $k_{\parallel}$. In the context
of ITG, this implies picking a $k_{\parallel}$ based on linear analysis
(section~\ref{subsec:Choice-of-parallel-wavenumber}) together with
zonal modes that have $k_{\parallel}=0$ along with an equation for
the parallel ion velocity, $v_{\parallel}$. This couples the equations
for pressure and electrostatic potential through parallel compression,
introducing a 3D effect that is generally referred to as the slab
ITG (sITG) mode~\citep{Rudakov_1961,Coppi_1967,Lee_1986}. Truncating
the parallel dynamics to a single $k_{\parallel}$ mode by replacing
the parallel derivative with $\nabla_{\parallel}\to ik_{\parallel}$
only for non-zonal fluctuations ensures that $k_{y}=0$ coincides
with $k_{\parallel}=0$, representing zonal modes~\citep{Numata_2007}.
Applying this truncation to the 3D ITG model given in reference~\citealp{Paramasivam_2026}
that conserves potential vorticity, $\mathrm{PV}=\nabla^{2}\phi-\tau\widetilde{\phi}+P/\Gamma+(\kappa_{n}-[\kappa_{n}+\kappa_{T}]/\Gamma)x$,
we obtain
\begin{align}
\partial_{t}P & +\{\phi,P\}+\Gamma\boldsymbol{\nabla}\cdot\{\boldsymbol{\nabla}\phi,P\}+(\kappa_{n}+\kappa_{T})\partial_{y}\phi\nonumber \\
 & +\Gamma(\kappa_{n}+\kappa_{T})\partial_{y}\nabla^{2}\phi-\Gamma\kappa_{B}\partial_{y}P=-\Gamma ik_{\parallel}\widetilde{v}_{\parallel}+D_{P}\,,\label{eq:itg3d_pv-1}\\
\partial_{t}v_{\parallel} & +\{\phi,v_{\parallel}\}=-ik_{\parallel}(\widetilde{\phi}+\widetilde{P})+D_{v}\,,\label{eq:itg3d_pv-2}\\
\partial_{t}(\tau\widetilde{\phi}-\nabla^{2}\phi) & +\{\phi,(\tau\widetilde{\phi}-\nabla^{2}\phi)\}+\boldsymbol{\nabla}\cdot\{\boldsymbol{\nabla}\phi,P\}+\kappa_{n}\partial_{y}\phi\nonumber \\
 & +(\kappa_{n}+\kappa_{T})\partial_{y}\nabla^{2}\phi-\kappa_{B}\partial_{y}P=-ik_{\parallel}\widetilde{v}_{\parallel}+D_{\phi}\,,\label{eq:itg3d_pv-3}
\end{align}
assuming $k_{\parallel}/\kappa_{n}\sim\mathcal{O}(\epsilon)$ (where
$\epsilon\coloneqq\rho_{i}/L_{n}$, with $\rho_{i}$ the reference
ion gyroradius and $L_{n}$ the background density gradient length
scale) and no background parallel velocity gradient, in addition to
the ordering assumptions and non-dimensionalization already assumed
in that paper. Here, $\phi$ is the electric potential, $v_{\parallel}$
is the parallel ion velocity fluctuation and $P$ is the isotropic
ion pressure fluctuation, all of which are appropriately non-dimensionalized.
$\Gamma$ is the specific heat ratio and $\tau=T_{i0}/T_{e0}$ is
the ion-to-electron temperature ratio. Here, $\tau\sim\mathcal{O}(1)$
since ions are hot. In addition, $\kappa_{n}$ and $\kappa_{T}$ are
the inverse gradient length scales of background density and temperature
respectively normalized by the ion gyroradius. $\kappa_{B}$ is the
magnetic curvature and inverse gradient length scale of the magnetic
field (which are equal in the $\beta\sim\epsilon^{2}$ limit) normalized
by the ion gyroradius. We assume the plasma to be quasineutral with
adiabatic electrons, $n_{i}=n_{e}=\tau\widetilde{\phi}$, where $\widetilde{\phi}\coloneqq\phi-\overline{\phi}$
is the non-zonal component of $\phi$, where $\overline{\phi}=\int\mathrm{d}y~\phi/\int\mathrm{d}y$
is its zonal component. Finally, we drop the `$\perp$' from $\boldsymbol{k}_{\perp}$
and just use $\boldsymbol{k}$ for notational brevity. However, we
still use $k_{\parallel}$ for the parallel wavenumber.

Here, $(x,y)$ denote the radial and binormal coordinates in the plane
perpendicular to the magnetic field direction $\boldsymbol{z}$, and
$\{\phi,Y\}$ represents the advection of $Y$ by the $\mathrm{E}\times\mathrm{B}$
velocity, $\boldsymbol{v}_{E}=\boldsymbol{z}\times\boldsymbol{\nabla}\phi$.
Thus, $\kappa_{n}\partial_{y}\phi$ and $(\kappa_{n}+\kappa_{T})\partial_{y}\phi$
represent the advection of the background density and pressure gradients
respectively. $\boldsymbol{\nabla}\cdot\{\boldsymbol{\nabla}\phi,P\}$
in the potential equation arises from the FLR contribution to the
divergence of the ion polarization current~\citep{Brizard_1992}.
Similarly, $\Gamma\boldsymbol{\nabla}\cdot\{\boldsymbol{\nabla}\phi,P\}$
is the FLR nonlinearity in the pressure equation that needs to be
retained to conserve our form of potential vorticity. These FLR nonlinearities
are important for destabilizing zonal flows close to marginality.
In addition $(\kappa_{n}+\kappa_{T})\partial_{y}\nabla^{2}\phi$ is
the FLR term due to the diamagnetic advection of vorticity by the
background pressure gradient. Finally, the cross-term $\kappa_{B}\partial_{y}P$
represents the divergence of the diamagnetic current due to magnetic
curvature and $\nabla B$ and is responsible for the toroidal-ITG
(tITG) instability. 

This system has two energy-like quadratic quantities that are nonlinearly
conserved: the drift-wave total energy (equivalent to the electrostatic
invariant~\citep{Plunk_2010} in the fluid ($k^{2}\rho^{2}_{i}\ll1$)
limit) and the parallel energy. These are given as $E_{\mathrm{tot}}=\langle\tau\widetilde{\phi}^{2}+(\boldsymbol{\nabla}\phi)^{2}\rangle/2$
and $E_{\parallel}=\langle v^{2}_{\parallel}\rangle/2$, where the
angle brackets denote box average. These quantities would be conserved,
in the inviscid and gradient-less limit, provided $k_{\parallel}=0$.
In addition, retaining the FLR nonlinearity in the pressure equation
breaks the nonlinear conservation of both the internal energy due
to pressure perturbations defined as $E_{P}=\langle P^{2}\rangle/2$,
and the 3D total energy, $E^{\mathrm{3D}}_{\mathrm{tot}}=\langle\tau\widetilde{\phi}^{2}+(\boldsymbol{\nabla}\phi)^{2}+v^{2}_{\parallel}+P^{2}/\Gamma\rangle/2$.
The 3D total energy, resembling free energy, is conserved by the linear
parallel coupling unlike $E_{\mathrm{tot}}$, $E_{\parallel}$, and
$E_{P}$. On the other hand, the potential enstrophy, $W=\langle(\nabla^{2}\phi-\tau\widetilde{\phi}+P/\Gamma)^{2}\rangle/2$,
is conserved nonlinearly even for finite $k_{\parallel}$. This is
a feature of this system as it was intentionally structured to conserve
potential vorticity defined as $\nabla^{2}\phi-\tau\widetilde{\phi}+P/\Gamma+(\kappa_{n}-[\kappa_{n}+\kappa_{T}]/\Gamma)x$,
where $\nabla^{2}\phi-\tau\widetilde{\phi}+P/\Gamma$ is the perturbed
potential vorticity.

Here, unlike in reference~\citealp{Paramasivam_2026}, we do not
need hypoviscosity since the system naturally saturates (see section~\ref{sec:Nonlinear-simulations}).
In contrast, the hyperviscosity values are chosen in such a way to
sufficiently damp medium to large wavenumber modes in the presence
of FLR nonlinearities. We use the same hyperviscosity coefficient
$\nu$ for all three fields and thus, $D_{P}=\nu\nabla^{6}P$, $D_{v}=\nu\nabla^{6}v_{\parallel}$
and $D_{\phi}=\nu\nabla^{6}(\tau\widetilde{\phi}-\nabla^{2}\phi)$.

Note that we can define three regimes depending on parallel wavenumber:
$k_{\parallel}\ll\kappa_{B}$ (tITG), $k_{\parallel}\sim\kappa_{B}$
(both), and $k_{\parallel}\gg\kappa_{B}$ (sITG) {[}i.e., with $\kappa_{B}/\kappa_{n}\sim\mathcal{O}(\epsilon)${]}.
However, for $k_{\parallel}\gg\kappa_{B}$, one should still have
$\kappa_{n}\gg k_{\parallel}$ so that the ordering of the model does
not become inconsistent, as higher-order parallel terms ($\sim\nabla_{\parallel}\nabla^{2}$)
would start to become significant. This gives us a good starting point
for the appropriate value of $k_{\parallel}$ that one would use in
a nonlinear simulation.

The 2D3C system can be viewed as a bridge between 2D and 3D systems
allowing us to capture some 3D physics while staying in 2D. Note that
this system is still fundamentally 2D (sometimes also called 2.5D,
or two and a half dimensions) since all nonzonal fluctuations are
retained only for a single finite $k_{\parallel}$, while the nonzonal
$k_{\parallel}=0$ modes are neglected. Moving to a sparse 3D system
would require retaining nonzonal $k_{\parallel}=0$ modes together
with finite-$k_{\parallel}$ modes.

Although the additional $v_{\parallel}$ equation increases the computational
cost a bit, it is nevertheless simpler compared to a full 3D simulation
that would be at least $n_{k_{\parallel}}$ times more computationally
expensive, where $n_{k_{\parallel}}$ is the number of resolved parallel
wavenumbers. Moreover, the additional FLR nonlinearity in the pressure
equation does not actually slow down the simulation since it is the
exact same term in the potential equation and therefore is computed
only once.

\section{Linear analysis and the effect of $k_{\parallel}$}\label{sec:Linear-analysis}

\begin{figure*}
\begin{centering}
\includegraphics[width=1\textwidth]{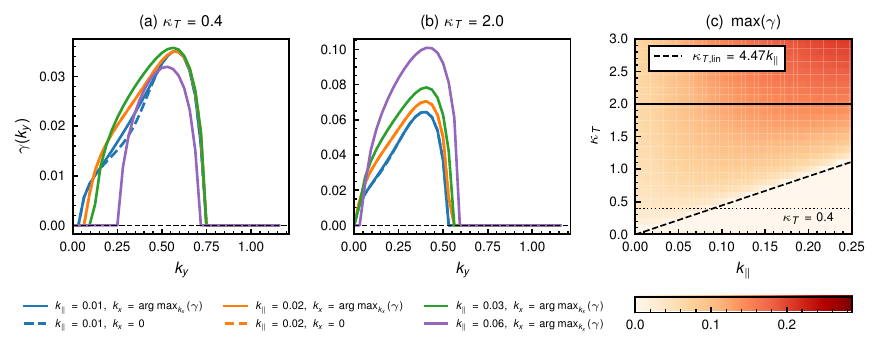}
\par\end{centering}
\caption{(a) The linear growth rate, $\gamma(k_{y})$, for $\kappa_{T}=0.4$
in the inviscid limit: finite $k_{x}$ effects are observed only for
low $k_{\parallel}$. In addition, the maximum increases up to $k_{\parallel}=0.03$,
but decreases when $k_{\parallel}$ is increased to $k_{\parallel}=0.06$.
(b) $\gamma(k_{y})$ for $\kappa_{T}=2.0$ in the inviscid limit:
finite $k_{x}$ effects exist for $k_{\parallel}=0.01$ but are relatively
negligible. Furthermore, the maximum increases with the parallel wavenumber
up to $k_{\parallel}=0.06$. (c) Maximum growth rate scanned over
$k_{\parallel}$ and $\kappa_{T}$ in the inviscid limit. The linear
threshold $\kappa_{T,\mathrm{lin}}$ for non zero growth rate linearly
increases with $k_{\parallel}$ as $\kappa_{T,\mathrm{lin}}=4.47k_{\parallel}$.
The dotted and solid horizontal lines correspond to $\kappa_{T}=0.4$
and $\kappa_{T}=2.0$ respectively.}\label{fig:gam_vs_ky}
\end{figure*}

We consider the linear properties of the system for low ($\kappa_{T}=0.4$)
and high ($\kappa_{T}=2.0$) temperature gradients for a detailed
comparison of a case close to marginality and one far from marginality.
Figure~\ref{fig:gam_vs_ky} shows the linear growth rate of the 2D3C
system as a function of $k_{y}$ for $k_{\parallel}\in\{0.01,0.02,0.03,0.06\}$
in the dissipationless limit. For $k_{\parallel}\le0.01$ (solid and
dashed blue curves), we find that the most unstable mode has a finite
$k_{x}$ (like in reference~\citealp{Paramasivam_2026}) for $k_{y}<k_{y,\mathrm{max}}$
(where $k_{y,\mathrm{max}}$ is the wavenumber of maximum growth rate)
as opposed to $k_{x}=0$ that one might typically expect. This effect
is relatively negligible for $\kappa_{T}=2.0$ (figure~\ref{fig:gam_vs_ky}(b)).
However, for $k_{\parallel}=0.02$ and above, it is always $k_{x}=0$
that maximizes the growth rate at all $k_{y}$ (dashed orange curves
trace the solid orange curve). Therefore, when the slab mode starts
to be significant, the finite $k_{x}$ maximization of the growth
rate disappears.

In addition, the maximum growth rate for $\kappa_{T}=0.4$ first increases
slightly {[}from $k_{\parallel}=0.01$ to $k_{\parallel}=0.03$ in
figure~\ref{fig:gam_vs_ky}(a){]} and then decreases with $k_{\parallel}$,
whereas for $\kappa_{T}=2.0$ it increases with $k_{\parallel}$ up
to $k_{\parallel}=0.06$. The dependence of the maximum growth rate
$\gamma_{\mathrm{max}}(k_{\parallel})$ on $\kappa_{T}$ can be seen
more clearly in figure~\ref{fig:gam_vs_ky}(c) which shows the maximum
growth rate scanned over $k_{\parallel}$ and $\kappa_{T}$ ($\kappa_{T}=0.4$
and $\kappa_{T}=2.0$ are indicated by dotted and solid horizontal
lines). In figure~\ref{fig:gam_vs_ky}(c), we also see that there
is a $\kappa_{T,\mathrm{lin}}=4.47k_{\parallel}$ line that serves
as the threshold for a non zero growth rate. Therefore, the lower
temperature gradient will limit how high $k_{\parallel}$ can be,
if one wishes to choose a single constant $k_{\parallel}$ for a 2D3C
system (see subsection~\ref{subsec:Choice-of-parallel-wavenumber}).

\subsection{Mixing length estimate}\label{subsec:Mixing-Length-Estimate}

\begin{figure*}
\begin{centering}
\includegraphics[width=1\textwidth]{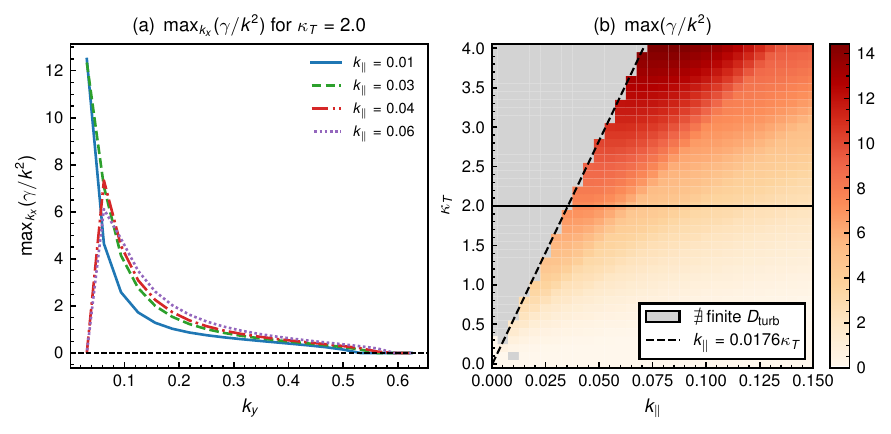}
\par\end{centering}
\centering{}\caption{(a) $\max_{k_{x}}(\gamma/k^{2})$ vs. $k_{y}$ for $\kappa_{T}=2.0$
in the inviscid limit: $\max_{k_{x}}(\gamma/k^{2})$ diverges as $k_{y}\to0$
for $k_{\parallel}=0.01,0.03$ (solid blue and dashed green curves)
and, in contrast, decreases to zero resulting in finite $D_{\mathrm{turb}}$
for $k_{\parallel}=0.04,0.06$ (dash-dotted red and dotted purple
curves). (b) $(\gamma/k^{2})_{\mathrm{max}}$ scanned over $k_{\parallel}$
and $\kappa_{T}$. The region shaded in gray, $k_{\parallel}<0.0176\kappa_{T}$,
is where a finite $D_{\mathrm{turb}}$ doesn't exist. The horizontal
line corresponds to $\kappa_{T}=2.0$ for which $\max_{k_{x}}(\gamma/k^{2})$
is plotted in (a).}\label{fig:Dturb}
\end{figure*}

We can estimate the turbulent diffusivity using the simple ansatz,
$D_{\mathrm{turb}}\sim(\gamma/k^{2})_{\mathrm{max}}$, as given by
the mixing-length estimate~\citep{Kadomtsev_1965} and resonance
broadening theory~\citep{Dupree_1966,Dupree_1967,Weinstock_1969,Weinstock_1970}.
To see if the diffusivity estimate is finite, we plot $\gamma/k^{2}$
maximized over $k_{x}$ as a function of $k_{y}$ for $\kappa_{T}=2.0$
and $\nu=0$ in figure~\ref{fig:Dturb}(a). For $k_{\parallel}=0.01,0.03$,
$\max_{k_{x}}(\gamma/k^{2})$ diverges as $k_{y}\to0$ implying that
no finite $D_{\mathrm{turb}}$ exists. In contrast, for $k_{\parallel}=0.04$
and $k_{\parallel}=0.06$, a finite $D_{\mathrm{turb}}$ exists. Hence,
we expect $\kappa_{T}=2.0$ simulations (in the high-transport regime)
for $k_{\parallel}\ge0.04$ to saturate without having to use large-scale
dissipation~\citep{Paramasivam_2026}. This is seen more clearly
in figure~\ref{fig:Dturb}(b) where the $k_{\parallel}\approx0.0176\,\kappa_{T}$
line separates the region where finite $D_{\mathrm{turb}}$ does not
exist (shaded in gray) and the region where finite $D_{\mathrm{turb}}$
does exist. 

As a corollary, for a given $k_{\parallel}$, we can write $\kappa_{T}\approx56.82k_{\parallel}$
by inverting the $k_{\parallel}\approx0.0176\,\kappa_{T}$ prediction
as the nonlinear threshold that results in the high-transport regime.
Using also the $\kappa_{T,\mathrm{lin}}=4.47k_{\parallel}$ line as
the linear threshold, we conclude that the zonal-flow-dominated regime
is enclosed between the threshold for linear instability and the threshold
for finite mixing-length diffusivity, $\kappa_{T}\in[4.47k_{\parallel},56.82k_{\parallel}]$.
This provides us with a \emph{linear estimate} of the Dimits shift,
as the shift between the linear threshold and the nonlinear threshold
estimated using our mixing length estimate as for example $\kappa_{T,\mathrm{nl}}-\kappa_{T,\mathrm{lin}}\approx52.35k_{\parallel}$.
Note that it would be impossible to use such an analysis, for example,
for the Hasegawa--Wakatani system, which displays a zonal-flow-dominated
regime as well. This is partly because in this model, the resistive
$C(\widetilde{\phi}-\widetilde{n})$ term (where $C\propto k^{2}_{\parallel}/\eta_{e\parallel}$
is the adiabaticity parameter and $\eta_{e\parallel}$ is the parallel
electron resistivity) that provides the sole coupling that enables
the density-gradient-driven instability, also acts as an effective
large-scale dissipation in the high-transport regime. In contrast,
in our ITG model, large-scale energy is removed by parallel coupling
(or hypoviscous damping in the purely 2D case), which are clearly
distinct from the curvature coupling that enables the toroidal instability.

\subsection{Choice of $k_{\parallel}$ for simulation}\label{subsec:Choice-of-parallel-wavenumber}

We choose $k_{\parallel}$ such that it is high enough for the $\kappa_{T}=2.0$
simulation to saturate, based on the mixing length estimate but low
enough so that it is also linearly unstable for the low gradient case.
We choose $k_{\parallel}=0.06$ as a compromise, since it allows the
$\kappa_{T}=2.0$ case to saturate without huge fluctuations in the
heat flux for example in contrast to $k_{\parallel}=0.03$, where
large fluctuations cause the heat flux to overshoot and reach negative
values multiple times. This is also why we use $\kappa_{T}=0.4$ as
the lower gradient case, because $\kappa_{T}=0.2$ (used in reference~\citealp{Paramasivam_2026})
is stable for $k_{\parallel}=0.06$ and $\kappa_{T}=0.3$ is too close
to the linear threshold when $\nu=0.1$. For the lower temperature
gradients, the system is zonal flow dominated and thus, the value
of $k_{\parallel}$ could as well be zero. However, we keep the finite
$k_{\parallel}$ so that we can study the exact same 2D3C system for
two different temperature gradient regimes.

\section{Nonlinear simulations}\label{sec:Nonlinear-simulations}

A pseudo-spectral code with a fourth-order exponential time-differencing
Runge-Kutta (ETDRK4) scheme~\citep{Kassam_2005,Gurcan_etdrk4cp_github}
is used to simulate the 2D3C ITG system, based on the code used in
reference~\citealp{Paramasivam_2026} for 2D simulations~\citep{Paramasivam_itg2d-flr-fluid_2026}.
The initial Fourier amplitudes of the three perturbed fields are Gaussian
distributions of the form, $10^{-6}\exp(-k^{2}/100)$, together with
randomly assigned phases. The simulations in this study only vary
the temperature gradient ($\kappa_{T}$) and the box size ($L$) running
up to $t=500\gamma^{-1}_{\mathrm{max}}$, where $\gamma_{\mathrm{max}}$
is the maximum growth rate.

The simulation parameters, inspired by the CYCLONE base case (CBC),
are given in table~\ref{tab:sim_params}. We set $k_{\parallel}=0.06$
and the other parameters are the same as in reference~\citealp{Paramasivam_2026}
for 2D simulations except for the box size. Note that to study spectra,
spectral fluxes, and inter-field transfers of the system we use a
larger box size of $L=128\pi$ as opposed to $L=64\pi$ due to the
need for low $k$ modes whose role in saturation of the 2D3C system
is discussed in the upcoming subsections. Nonetheless, we show the
evolution of $L=64\pi$ simulations alongside that of $L=128\pi$
in subsection~\ref{subsec:Bifurcation}. In addition, we also use
$L=96\pi$ and $L=160\pi$ to study the effect of box size in subsection~\ref{subsec:Effect-of-box-size}.
The typical correlation length for ITG from experiments is $l_{c}=5\text{--}10\rho_{i}$~\citep{Rhodes_2002}.
The physical domain sizes of our boxes range from $L_{\mathrm{phys}}=64\pi\rho_{i}\approx200\rho_{i}$
to $L_{\mathrm{phys}}=160\pi\rho_{i}\approx500\rho_{i}$. Therefore,
all the box sizes are large enough for the simulation to avoid self-correlation
of turbulent structures.

As in reference~\citealp{Paramasivam_2026}, we use a hyperviscosity
coefficient, $\nu=0.1$, to sufficiently damp small-scale numerical
instabilities. This has the obvious physical effect of killing off
most $k>1$ dynamics, which is consistent with the small wavenumber
assumption that is used to arrive at the original 3D PV ITG model.
Note that while the $\mathrm{E}\times\mathrm{B}$ nonlinearity typically
does not need such a large hyperviscosity, the inaccuracies of the
nonlinear FLR corrections, that are practically obtained by a series
expansion, require it.

\begin{table}
\centering{}%
\begin{tabular}{|c|c|}
\hline 
Parameters & Values\tabularnewline
\hline 
\hline 
$N_{px},N_{py}$ & $1024$\tabularnewline
\hline 
$N_{x},N_{y}$ & $682$\tabularnewline
\hline 
$L_{x},L_{y}$ & $64\pi,96\pi,128\pi,160\pi$ \tabularnewline
\hline 
$\tau$ & $1$\tabularnewline
\hline 
$\Gamma$ & $5/3$\tabularnewline
\hline 
$\kappa_{B}$ & $0.02$\tabularnewline
\hline 
$\kappa_{n}$ & $0.2$\tabularnewline
\hline 
$\kappa_{T}$ & $0.4,2.0$\tabularnewline
\hline 
$\nu$ & $0.1$\tabularnewline
\hline 
$k_{\parallel}$ & $0.06$\tabularnewline
\hline 
\end{tabular}\caption{Simulation parameters: $N_{px,y}$ is the padded resolution and $N_{x,y}=2\lfloor N_{px,y}/3\rfloor$
corresponding to a maximum wavenumber of $k_{x,y,\mathrm{max}}=\pi N_{x,y}/L_{x,y}$.
Here, $L_{x}=L_{y}\equiv L$ denotes the box size and $L_{x,y}=128\pi$
is the primary box size, $L_{x,y}=64\pi$ is the box size from reference~\citealp{Paramasivam_2026},
and $L_{x,y}=96\pi,160\pi$ are additional sizes used for the box-size
scan. $\nu$ is the hyperviscosity coefficient of $P$, $v_{\parallel}$,
and $\tau\widetilde{\phi}-\nabla^{2}\phi$. $k_{\parallel}$ is the
parallel wavenumber.}\label{tab:sim_params}
\end{table}

\subsection{Bifurcation}\label{subsec:Bifurcation}

\begin{figure*}
\centering{}\includegraphics[width=1\textwidth]{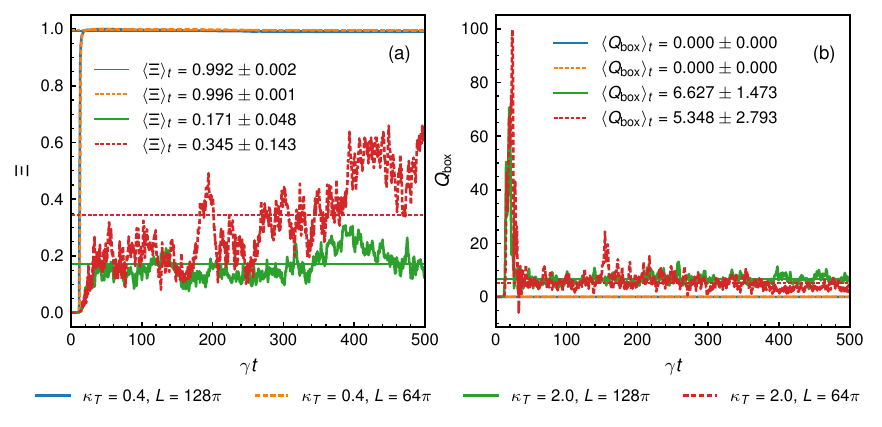}\caption{(a) Zonal kinetic energy fraction ($\Xi$) and (b) box-averaged heat
flux ($Q_{\mathrm{box}}$) vs.\ $\gamma t$, where the time is normalized
by the maximum linear growth rate, for $L=128\pi$ with $\kappa_{T}=0.4$
(solid blue) and $\kappa_{T}=2.0$ (solid green), and $L=64\pi$ with
$\kappa_{T}=0.4$ (dashed orange) and $\kappa_{T}=2.0$ (dashed red).
Horizontal lines and legend entries show the time averages (mean $\pm$
standard deviation) over $\gamma t\in[100,500]$. For $L=64\pi$ and
$\kappa_{T}=2.0$ (dashed red), $Q_{\mathrm{box}}$ momentarily dips
to negative values around $\gamma t\approx32$.}\label{fig:evol_2d3c}
\end{figure*}

The evolution of the zonal kinetic energy fraction, $\Xi\coloneqq E_{\mathrm{kin,ZF}}/E_{\mathrm{kin}}$~\citep{Numata_2007,Guillon_2025},
and box-averaged heat flux, $Q_{\mathrm{box}}=\langle-\partial_{y}\phi P\rangle$,
up to $\gamma_{\mathrm{max}}t=500$ (hereafter we write $\gamma t\equiv\gamma_{\mathrm{max}}t$
for brevity) are plotted in figure~\ref{fig:evol_2d3c}. Here, $E_{\mathrm{kin}}\coloneqq\langle|\boldsymbol{\nabla}\phi|^{2}\rangle/2$
is the kinetic energy and $E_{\mathrm{kin,ZF}}\coloneqq\langle(\partial_{x}\overline{\phi})^{2}\rangle/2$
is the zonal-flow (ZF) kinetic energy. We observe that the 2D3C system,
for $L=128\pi$ and $\kappa_{T}=0.4$ (solid blue) saturates to a
zonal-flow-dominated state with $\langle\Xi\rangle_{t}=0.992$ and
$\langle Q_{\mathrm{box}}\rangle_{t}=0.000$, where $\langle\Xi\rangle_{t}$
and $\langle Q_{\mathrm{box}}\rangle_{t}$ are the time averages of
$\Xi$ and $Q_{\mathrm{box}}$ during $\gamma t\in[100,500]$. When
$\kappa_{T}=2.0$ (solid green), the simulation saturates to $\langle\Xi\rangle_{t}=0.171$
and $\langle Q_{\mathrm{box}}\rangle_{t}=6.627$ without the need
for hypoviscosity. The saturation, without large-scale dissipation,
is due to the slab mode that is introduced in the system and we observe
slightly higher values for the zonal fraction compared to the 2D case
with hypoviscosity for $\kappa_{T}=2.0$~\citep{Paramasivam_2026}.

For $L=64\pi$ and $\kappa_{T}=0.4$ (dashed orange), the system saturates
to a zonal-flow-dominated state with $\langle\Xi\rangle_{t}=0.996$
and $\langle Q_{\mathrm{box}}\rangle_{t}=0.000$. When $\kappa_{T}=2.0$
(dashed red), $\langle\Xi\rangle_{t}=0.345$ and $\langle Q_{\mathrm{box}}\rangle_{t}=5.348$.
Note that, for $\kappa_{T}=2.0$, the box-averaged heat flux actually
dips to negative values (around $\gamma t\approx32$) before saturating
to a finite positive value, which is contradictory to the expectation
that the box-averaged heat flux is always radially outwards due to
the direction of the temperature gradient. However, turbulent systems
are well known to provide extreme events, which may cause such behavior
momentarily. Additionally, the zonal kinetic energy fraction varies
a lot during the $\kappa_{T}=2.0$ evolution due to the formation
of large scale structures in the pressure field and eventually the
zonal fraction increases to around $0.6$ at $\gamma t=500$ and $0.8$
at $\gamma t=1000$. This irregular evolution and saturation of $\Xi$
and $Q_{\mathrm{box}}$ are due to the box size being small and thereby
a lack of low-$k$ modes as discussed later in subsection~\ref{subsec:Effect-of-box-size}.

Finally, note that the zonal evolution equation of the system is determined
by the radial derivatives of $\mathrm{E}\times\mathrm{B}$ Reynolds
stress and the diamagnetic stress~\citep{Smolyakov_2000,Ivanov_2020,Sarazin_2021,Dif-Pradalier_2022,Paramasivam_2026}
but has no contribution from the finite $k_{\parallel}$ parallel
coupling terms since their zonal average is zero. Therefore, the direct
effects of the parallel coupling terms that are introduced are largely
linear, although they might affect the amplitudes and phases of the
fields leading to a change in nonlinear stresses.

\subsection{Inter-field energy transfer due to parallel coupling}\label{subsec:Inter-field-transfer}

We now study the inter-field transfers associated with the parallel
coupling terms to understand their role in the saturation of the system
in the high-transport regime. We look at the quadratic `energies'
of the system including the internal energy from pressure $E_{P}=\langle P^{2}\rangle/2$,
which would be conserved if not for the FLR nonlinearity in the pressure
equation. The instantaneous spectra of these quantities are given
as
\begin{align}
E_{P}(k,t) & =\frac{1}{2\Delta k}\sum_{k<\left|\boldsymbol{q}\right|\le k+\Delta k}|P_{\boldsymbol{q}}|^{2}\,,\label{eq:EPk}\\
E_{\parallel}(k,t) & =\frac{1}{2\Delta k}\sum_{k<\left|\boldsymbol{q}\right|\le k+\Delta k}|v_{\parallel\boldsymbol{q}}|^{2}\,,\label{eq:EVk}\\
E_{\mathrm{tot}}(k,t) & =\frac{1}{2\Delta k}\sum_{k<\left|\boldsymbol{q}\right|\le k+\Delta k}(\tau\mathds{1}_{q_{y}\neq0}+q^{2})|\phi_{\boldsymbol{q}}|^{2}\,,\label{eq:Ek}\\
W(k,t) & =\frac{1}{2\Delta k}\sum_{k<\left|\boldsymbol{q}\right|\le k+\Delta k}|-q^{2}\phi_{\boldsymbol{q}}-\tau\mathds{1}_{q_{y}\neq0}\phi_{\boldsymbol{q}}+P_{\boldsymbol{q}}/\Gamma|^{2}\,,\label{eq:Wk}
\end{align}

\noindent where $\mathds{1}_{q_{y}\neq0}$ is the indicator function
that is $1$ for $q_{y}\neq0$ and $0$ for $q_{y}=0$ and $\Delta k$
is the wavenumber shell width. The spectral budgets for $E_{P}(k)$,
$E_{\parallel}(k)$, $E_{\mathrm{tot}}(k)$, and $W(k)$ are given
by time-averaging their instantaneous spectra evolution equations
over a finite duration after saturation ($\langle\partial_{t}(\cdots)\rangle_{t}=0$),
\begin{align}
\partial_{k}\Pi^{(\phi)}_{P}(k)+\partial_{k}N^{(\mathrm{FLR})}_{P}(k) & =f_{P}(k)+s_{P}(k)-d_{P}(k)\,,\label{eq:EPk_budget}\\
\partial_{k}\Pi_{\parallel}(k) & =s^{(\phi)}_{\parallel}(k)+s^{(P)}_{\parallel}(k)-d_{\parallel}(k)\,,\label{eq:EVk_budget}\\
\partial_{k}\Pi^{(\phi)}_{E}(k)+\partial_{k}\Pi^{(d)}_{E}(k) & =f_{E}(k)+s_{E}(k)-d_{E}(k)\,,\label{eq:Ek_budget}\\
\partial_{k}\Pi_{W}(k) & =f_{W}(k)-d_{W}(k)\,.\label{eq:Wk_budget}
\end{align}

Here, $\Pi^{(\phi)}_{P}(k)$ is the $\mathrm{E}\times\mathrm{B}$
spectral flux of $E_{P}$ and $N^{(\mathrm{FLR})}_{P}(k)$ is the
non-conservative FLR transfer, which does not vanish at $k\to\infty$
and is therefore denoted by $N$. Furthermore, $\Pi_{\parallel}(k)$
is the spectral flux of the parallel energy, $\Pi^{(\phi)}_{E}(k)$
and $\Pi^{(d)}_{E}(k)$ are the $\mathrm{E}\times\mathrm{B}$ and
diamagnetic components of the spectral flux of drift-wave total energy,
$\Pi_{E}(k)=\Pi^{(\phi)}_{E}(k)+\Pi^{(d)}_{E}(k)$, and $\Pi_{W}(k)$
is the spectral flux of potential enstrophy. The terms $f_{P}(k)$,
$f_{E}(k)$, and $f_{W}(k)$ are the spectral productions of internal
energy from pressure, drift-wave total energy, and potential enstrophy
respectively. Note that the parallel energy budget does not have any
production term. The terms $s_{P}(k)$, $s^{(\phi)}_{\parallel}(k)$,
$s^{(P)}_{\parallel}(k)$, and $s_{E}(k)$ represent the inter-field
transfers arising from the linear parallel coupling, defined explicitly
below. Finally, $d_{P}(k)$, $d_{\parallel}(k)$, $d_{E}(k)$, and
$d_{W}(k)$ are the spectral dissipations arising from hyperviscosity. 

The expressions for the terms in the $E_{P}(k)$ and $E_{\parallel}(k)$
budgets are given in appendix~\ref{appsec:spectral_fluxes}. Additionally,
the expressions for all the spectral fluxes, production terms, and
hyperviscous dissipation terms of $E_{\mathrm{tot}}(k)$ and $W(k)$
budgets are the same as in reference~\citealp{Paramasivam_2026}
for the 2D PV-ITG system. Finally, note that the potential enstrophy
budget has no inter-field transfer term because the parallel coupling
terms in the pressure and potential equations cancel out in the potential
vorticity conservation equation.

In the $E_{\parallel}(k)$ budget, the linear inter-field energy transfer
terms due to the parallel coupling are given as
\begin{align}
s^{(P)}_{\parallel}(k) & =\frac{1}{\Delta k}\Re\left(\sum_{k<\left|\boldsymbol{q}\right|\le k+\Delta k}ik_{\parallel}\mathds{1}_{q_{y}\neq0}P^{*}_{\boldsymbol{q}}v_{\parallel\boldsymbol{q}}\right)\,,\label{eq:s_parallel_P}\\
s^{(\phi)}_{\parallel}(k) & =\frac{1}{\Delta k}\Re\left(\sum_{k<\left|\boldsymbol{q}\right|\le k+\Delta k}ik_{\parallel}\mathds{1}_{q_{y}\neq0}\phi^{*}_{\boldsymbol{q}}v_{\parallel\boldsymbol{q}}\right)\,.\label{eq:s_parallel_phi}
\end{align}

\begin{figure*}
\centering{}\includegraphics[width=1\textwidth]{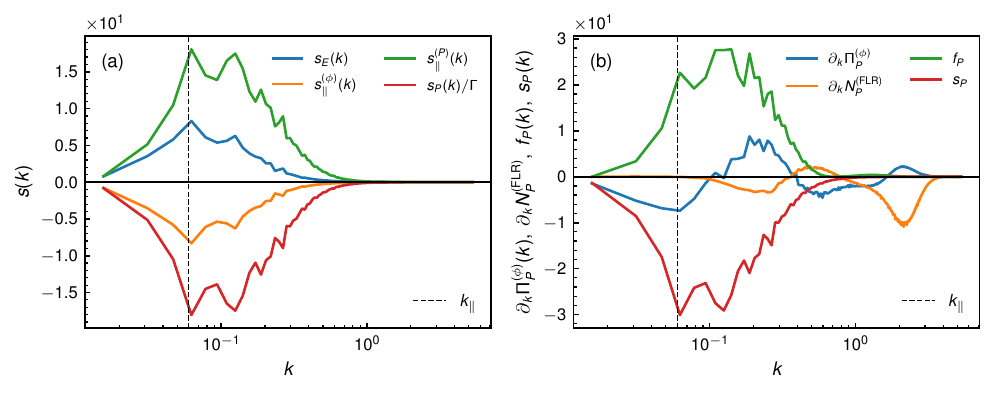}\caption{Inter-field energy transfers and scale-by-scale budget analysis of
$E_{P}(k)$ by time averaging the corresponding instantaneous quantities
over the duration $\gamma t\in[100,500]$ for $\kappa_{T}=2.0$ and
$L=128\pi$. The vertical dashed line corresponds to $k=k_{\parallel}=0.06$.
(a) The four linear inter-field energy transfer terms due to parallel
coupling in the energy budget equations are shown. We see that $s^{(\phi)}_{\parallel}(k)$
and $s_{P}(k)/\Gamma$ are negative and are equal in magnitude to
$s_{E}(k)$ and $s^{(P)}_{\parallel}(k)$ respectively resulting in
a vanishing sum for all $k$. (b) The spectral flux divergence and
FLR transfer divergence are balanced by the spectral production and
inter-field transfer terms in the budget equation~\ref{eq:EPk_budget}.
The inter-field transfer ($s_{P}(k)<0$) is a drain and overcomes
the production $f_{P}(k)>0$ around $k\approx0.1$ to balance the
negative flux divergence at low $k$.}\label{fig:sk_all_EPk_flux}
\end{figure*}

The parallel coupling links these terms to the corresponding inter-field
transfer terms in the $E_{P}(k)$ and $E_{\mathrm{tot}}(k)$ budgets
via $s_{P}(k)=-\Gamma s^{(P)}_{\parallel}(k)$ and $s_{E}(k)=-s^{(\phi)}_{\parallel}(k)$,
satisfying the equality $s_{P}(k)/\Gamma+s^{(P)}_{\parallel}(k)+s^{(\phi)}_{\parallel}(k)+s_{E}(k)=0$
as shown in figure~\ref{fig:sk_all_EPk_flux}(a) for $\kappa_{T}=2.0$
and $L=128\pi$. Consequently, these terms establish an inter-field
transfer channel between the different `energies'. This cancellation
reflects the conservation of the 3D quadratic quantity $E^{\mathrm{3D}}_{\mathrm{tot}}=E_{\mathrm{tot}}+E_{\parallel}+E_{P}/\Gamma$,
resembling free energy, by the linear parallel coupling.

At low wavenumbers, these inter-field transfer terms are rather large,
indicating that they play a key role in how the system saturates without
hypoviscosity. Since the spectral fluxes vanish at $k\to0$, a positive
flux divergence ($\partial_{k}\Pi(k)>0$) at low $k$ implies a positive
forward flux ($\Pi(k)>0$) and vice versa. In the $E_{P}$ budget,
the FLR transfer divergence is negligible at low $k$ ($\partial_{k}N^{(\mathrm{FLR})}_{P}(k)\approx0$),
and the dynamics are governed by the spectral production $f_{P}(k)$,
the inter-field transfer $s_{P}(k)$, and the $\mathrm{E}\times\mathrm{B}$
flux divergence ($\partial_{k}\Pi^{(\phi)}_{P}(k)<0$) as shown in
figure~\ref{fig:sk_all_EPk_flux}(b). Below $k\approx0.1$, the negative
inter-field transfer $s_{P}(k)<0$ overcomes the positive production
$f_{P}(k)>0$, so that $s_{P}(k)+f_{P}(k)<0$ balances this negative
$\partial_{k}\Pi^{(\phi)}_{P}(k)$. Here, $s_{P}(k)<0$ has the effect
of removing energy from $E_{P}$ at small wavenumbers. Note that the
spectral hyperviscous dissipations ($\propto\nu k^{6}$) are negligible
at low $k$, thereby dropping out of the low-$k$ budgets.

However, the parallel acoustic coupling does not dissipate energy
at low $k$. Rather, it extracts energy from $E_{P}(k)$ at low $k$
and converts it into $E_{\parallel}(k)$ and $E_{\mathrm{tot}}(k)$.
In the $E_{\parallel}(k)$ budget, the inter-field transfer due to
the coupling with the pressure, $s^{(P)}_{\parallel}(k)>0$, exceeds
the magnitude of the inter-field transfer due to the coupling with
the potential, $s^{(\phi)}_{\parallel}(k)<0$ as shown in figure~\ref{fig:sk_all_EPk_flux}(a).
This results in a net positive inter-field transfer $s_{\parallel}(k)=s^{(P)}_{\parallel}(k)+s^{(\phi)}_{\parallel}(k)>0$
that balances $\partial_{k}\Pi_{\parallel}(k)$. 

Simultaneously, the conjugate inter-field transfer $s_{E}(k)=-s^{(\phi)}_{\parallel}(k)$
injects energy into $E_{\mathrm{tot}}$, balancing $\partial_{k}\Pi_{E}(k)$
in the absence of a significant production term, $f_{E}(k)\approx0^{+}$.
Therefore, the parallel coupling term in the pressure equation drains
internal energy out of $E_{P}(k)$ and routes it through $v_{\parallel}$
into $E_{\parallel}(k)$ and $E_{\mathrm{tot}}(k)$ resulting in the
pathway $E_{P}\to E_{\parallel}\to E_{\mathrm{tot}}$.

\begin{figure*}
\centering{}\includegraphics[width=1\textwidth]{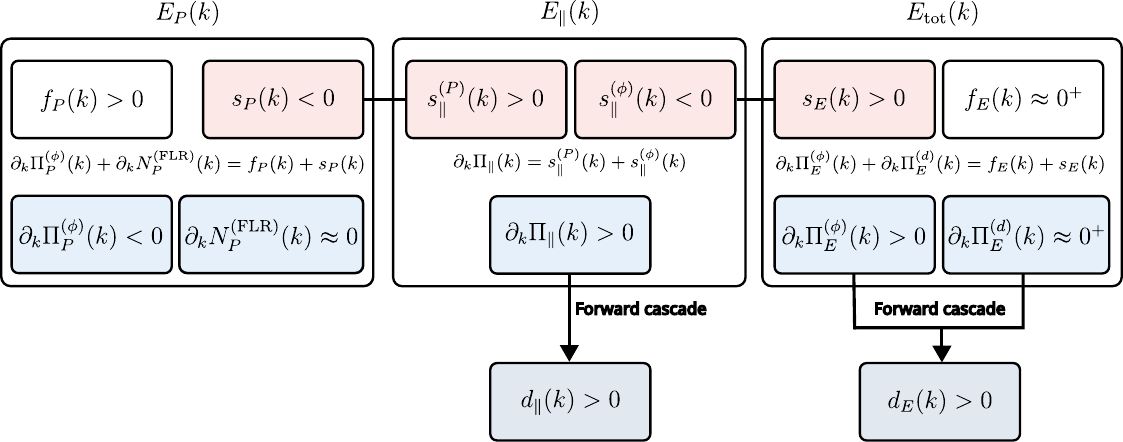}\caption{Schematic of small $k$ inter-field energy transfer pathway due to
parallel coupling for saturation across the internal energy from pressure
$E_{P}(k)$, parallel energy $E_{\parallel}(k)$, and drift-wave total
energy $E_{\mathrm{tot}}(k)$ budgets. Note that at low $k$ the spectral
dissipations are negligible. Horizontal lines indicate the inter-field
transfers ($s_{P}(k)=-\Gamma s^{(P)}_{\parallel}(k)$ and $s_{E}(k)=-s^{(\phi)}_{\parallel}(k)$).
In the $E_{P}(k)$ budget, the low-$k$ linear terms ($f_{P}(k)+s_{P}(k)<0$)
are balanced by $\partial_{k}\Pi^{(\phi)}_{P}(k)<0$, routing energy
through $v_{\parallel}$ coupling into $E_{\parallel}$ and $E_{\mathrm{tot}}$.
Both $E_{\parallel}$ and $E_{\mathrm{tot}}$ are nonlinearly transferred
forward ($\Pi_{\parallel}(k)>0$ and $\Pi_{E}(k)>0$) toward higher
wavenumbers, where the energy is removed by hyperviscous dissipation
($d_{\parallel}(k)>0$ and $d_{E}(k)>0$), bypassing the 2D inverse
cascade and arresting the associated box-sized condensation without
hypoviscous dissipation.}\label{fig:schematic_energy_transfer}
\end{figure*}

Unlike $E_{P}(k)$, both $E_{\parallel}(k)$ and $E_{\mathrm{tot}}(k)$
exhibit forward spectral fluxes at low $k$ as shown in appendix~\ref{appsec:spectral_fluxes}.
These fluxes nonlinearly transfer the converted energy to small scales,
where it is dissipated by the hyperviscosity, as summarized in the
schematic shown in figure~\ref{fig:schematic_energy_transfer}. This
prevents large-scale condensation without hypoviscosity. 

\subsection{Effect of box size}\label{subsec:Effect-of-box-size}

The box size used in reference~\citealp{Paramasivam_2026} ($L=64\pi$)
manages to capture the zonal-flow-dominated and high-transport regimes.
However, as seen in subsection~\ref{subsec:Bifurcation}, the saturation
of the high-transport regime ($\kappa_{T}=2.0$) exhibits a small
negative excursion in $Q_{\mathrm{box}}$ and large, irregular fluctuations
in $\Xi$ which eventually approaches $0.6$ at $\gamma t=500$. To
systematically test the effect of resolving smaller wavenumbers, we
perform simulations at four box sizes, $L\in\{64\pi,96\pi,128\pi,160\pi\}$
(corresponding to $k_{\mathrm{min}}\in\{0.03125,0.02083,0.015625,0.0125\}$),
while keeping the resolution constant, since small-scale dynamics
are made irrelevant by the large hyperviscosity coefficient anyway~\citep{Paramasivam_2026}.
All other parameters are the same as the ones listed in table~\ref{tab:sim_params}. 

We first compare the reference ($L=64\pi$) and primary ($L=128\pi$)
box sizes before examining the full four box-size scan. Increasing
the box size from $L=64\pi$ to $L=128\pi$ suppresses the large temporal
fluctuations in $\Xi$ and allows $Q_{\mathrm{box}}$ to peak at a
comparatively lower value and saturate without overshooting and reaching
negative values {[}figure~\ref{fig:evol_2d3c}(b), solid green{]}.
Having more low $k$ non zonal modes might result in relatively larger
nonlinear transfer of energy out of zonal modes leading to a lower
$\Xi$. This could be explained by the fact that the low-$k$ inter-field
transfer channel due to parallel coupling requires enough small wavenumber
modes to facilitate saturation, and at $L=128\pi$, the extra low-$k$
modes modulate the burst in the heat flux before nonlinear saturation. 

\begin{figure*}
\centering{}\includegraphics[width=1\textwidth]{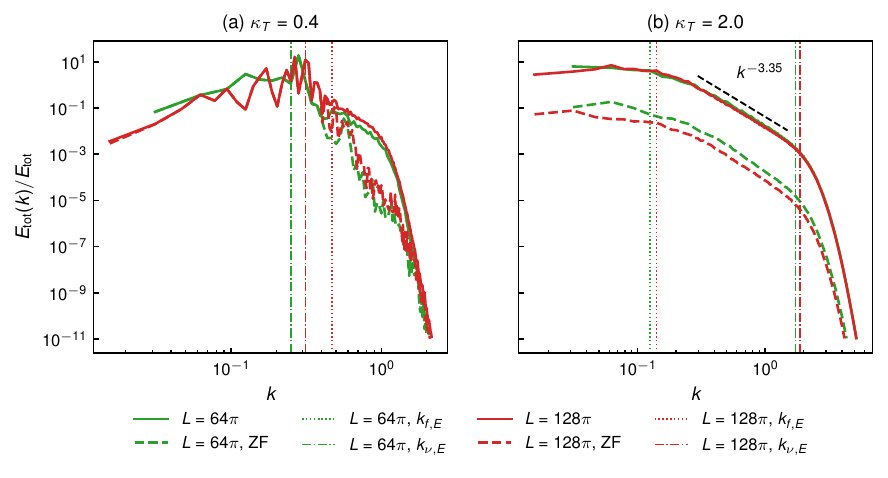}\caption{Normalized drift-wave total energy spectrum, $E_{\mathrm{tot}}(k)/E_{\mathrm{tot}}$,
vs. the perpendicular wavenumber, $k$, for $L=64\pi$ and $L=128\pi$.
Dashed lines show the corresponding zonal flow spectra normalized
by the same factor. (a) For $\kappa_{T}=0.4$, both spectra have similar
shapes and are positively sloped for $k<k_{f,E}$. (b) For $\kappa_{T}=2.0$,
unlike the $L=64\pi$ simulation, the $L=128\pi$ simulation exhibits
a positive slope for $k<0.0625$. The spectrum between $2k_{f,E}$
and $0.8k_{\nu,E}$ scales as $E_{\mathrm{tot}}(k)\sim k^{-3.35}$.}\label{fig:spectrum}
\end{figure*}

Averaging the instantaneous drift-wave total energy spectra (equation~\ref{eq:Ek})
over the domain $\gamma t\in[100,500]$ of the simulation {[}$E_{\mathrm{tot}}(k)${]}
and dividing by their drift-wave total energies {[}$E_{\mathrm{tot}}=\sum_{k}E_{\mathrm{tot}}(k)\Delta k${]}
we get the normalized wavenumber spectra. For clarity, we show a comparison
between the normalized spectra for just the reference ($L=64\pi$)
and primary ($L=128\pi$) box sizes in figure~\ref{fig:spectrum}.
Values of $E_{\mathrm{tot}}(k)/E_{\mathrm{tot}}$ less than or equal
to $10^{-11}$ are excluded from the plot because in any case the
simulations do not reliably resolve such small spectral amplitudes
due to numerical tolerances. For $\kappa_{T}=0.4$ both spectra have
similar shapes with a positive slope for $k<k_{f,E}$ and a steep
fall for $k>k_{\nu,E}$. Here, $k_{f,E}$ is the production scale
defined as the $k$ that maximizes the spectral production $f_{E}(k)$
and $k_{\nu,E}$ is the hyperviscous dissipation scale defined as
the $k$ that maximizes the spectral hyperviscous dissipation $d_{E}(k)$.
The only difference is that the $L=128\pi$ spectrum is lower than
that of the $L=64\pi$ spectrum in the domain $k<0.1$. 

In contrast, for $\kappa_{T}=2.0$, both spectra are dominated by
the non-zonal part and have relatively flatter spectra for $k<k_{f,E}$.
The larger box allows a positive slope that continues into smaller
$k$. This is also seen in the $E_{\parallel}$ spectrum as shown
in appendix~\ref{appsec:EVk}. The extended positive slope for $k<k_{f,E}$
corresponds to the effective large-scale dissipation due to the inter-field
transfer. The spectrum in the domain $(2k_{f,E},0.8k_{\nu,E})$ scales
as $E_{\mathrm{tot}}(k)\sim k^{-3.35}$, which is steeper than classical
forward enstrophy scaling exponent of $-3$, which is rather common
in not-so-high resolution simulations of 2D turbulence~\citep{Boffetta_2012}.

\begin{figure*}
\centering{}\includegraphics[width=1\textwidth]{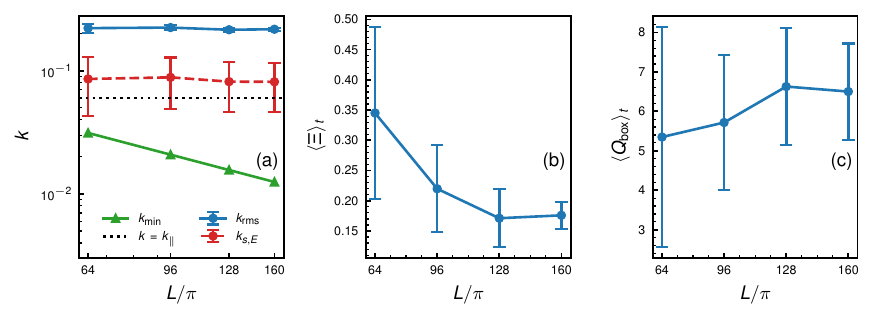}\caption{Box-size scans for $\kappa_{T}=2.0$. (a) Log-log plot of the root-mean-square
wavenumber ($k_{\mathrm{rms}}$), the linear inter-field transfer
scale ($k_{s,E}$) due to parallel coupling, and $k_{\mathrm{min}}$
versus the normalized box size ($L/\pi$). $k_{\mathrm{rms}}$ and
$k_{s,E}$ remain roughly constant after taking the error bars into
account. The horizontal dotted line corresponds to $k=k_{\parallel}$,
which is lower than $k_{s,E}$. (b) and (c) The time-averaged zonal
kinetic energy fraction and box-averaged heat flux against $L/\pi$.
The standard deviation of the $L=64\pi$ simulation is much higher
than in the larger box size simulations. Furthermore, there is a monotonic
decrease in $\langle\Xi\rangle_{t}$, and a corresponding increase
in $\langle Q_{\mathrm{box}}\rangle_{t}$ with the increase in box
size up to $L=128\pi$ and convergence between $L=128\pi$ and $L=160\pi$.
}\label{fig:comp_boxsize}
\end{figure*}

In figure~\ref{fig:comp_boxsize}(a), we plot the root-mean-square
wavenumber $k_{\mathrm{rms}}\coloneqq\langle\sqrt{\sum_{k}k^{2}E_{\mathrm{tot}}(k,t)/\sum_{k}E_{\mathrm{tot}}(k,t)}\rangle_{t}$
(blue), the minimum resolved wavenumber $k_{\mathrm{min}}=2\pi/L$
(green), and the inter-field transfer scale $k_{s,E}$ associated
with the parallel acoustic coupling (red) versus the box size $L$
for $\kappa_{T}=2.0$ simulations. $k_{s,E}$ is computed as the time
average ($\gamma t\in[100,500]$) of the $k$ at which $s_{E}(k,t)$
is maximum. The error bars are the corresponding standard deviations.
As the box size increases from $L=64\pi$ to $L=160\pi$, $k_{\mathrm{rms}}$
remains nearly flat compared to the $L^{-1}$ decrease of $k_{\mathrm{min}}$,
resulting in an approximately linear increase in $k_{\mathrm{rms}}/k_{\mathrm{min}}$.
This indicates that, for sufficiently large box sizes, there exists
an intrinsic physically meaningful, energy containing scale that is
reasonably separated from $k_{\mathrm{min}}$. 

Furthermore, $k_{s,E}$ remains nearly constant across box sizes and
is higher than $k_{\parallel}$. Therefore, the inter-field transfer
is not an artifact of the choice of box size. As seen in the spectral
budget discussions of the previous subsection, the energy conversion
$E_{P}\to E_{\parallel}\to E_{\mathrm{tot}}$ is governed by an intrinsic
physical scale of the 2D3C system. For the chosen parallel wavenumber
$k_{\parallel}$, the 2D3C system exhibits the scale ordering $k_{\parallel}<k_{s,E}\lesssim k_{f,E}<k_{\mathrm{rms}}$
across all box sizes $L\ge64\pi$ ($k_{f,E}$ vs $L$ is not shown).
Note also that at smaller box sizes ($L\le64\pi$), $k_{\mathrm{min}}$
approaches $k_{s,E}$, leaving very few resolved modes around and
below $k_{s,E}$ to mediate saturation through the low-wavenumber
inter-field transfer. This interpretation is consistent with the fact
that when we reduce $k_{\parallel}$ with the box size fixed at $L=64\pi$
for $\kappa_{T}=2.0$, the inter-field transfer rate decreases and
$k_{s,E}$ shifts to a lower value (from $k_{s,E}=0.086\pm0.043$
for $k_{\parallel}=0.06$ to $k_{s,E}=0.060\pm0.033$ for $k_{\parallel}=0.03$,
computed for $\gamma t\in[100,500]$) leaving an insufficient number
of modes for the inter-field transfer. Furthermore, we observe that
$s_{E}(k)$ is barely resolved for $L=64\pi$ with only one point
below its peak (see appendix~\ref{appsec:Inter-field-transfer-box-size}).
Therefore, $L=64\pi$ is the limiting box size for the chosen $k_{\parallel}$.
Even though the mixing-length estimate analysis gives a condition
on $k_{\parallel}$ (subsection~\ref{subsec:Mixing-Length-Estimate}),
we still require a box size sufficiently larger than $2\pi/k_{\parallel}$
to allow inter-field transfer to saturate the system.

Therefore, for a given parallel wavenumber $k_{\parallel}$, one needs
to include enough $k<k_{\parallel}<k_{s,E}$ modes to allow for the
inter-field transfer to saturate the system for temperature gradients
in the high-transport regime. As shown in subsection~\ref{subsec:Inter-field-transfer},
this low-$k$ inter-field transfer channel removes energy from large
scales and routes it to energies that forward cascade and dissipate
it at small scales, arresting the inverse cascade in a manner analogous
to the small-scale sITG-mediated saturation of reference~\citealp{Ivanov_2022}.
Thus, the hypoviscosity in reference~\citealp{Paramasivam_2026}
can be argued to mimic the low-$k$ `dissipation' effects of the 2D3C
system due to low-$k$ inter-field transfer.

Additionally, in figures~\ref{fig:comp_boxsize}(b) and~(c), we
plot the time-averaged ($\gamma t\in[100,500]$) zonal kinetic energy
fraction $\langle\Xi\rangle_{t}$ and box-averaged heat flux $\langle Q_{\mathrm{box}}\rangle_{t}$
against the box size (with error bars indicating one standard deviation).
At $L=64\pi$, where $k_{\mathrm{min}}$ is closer to $k_{s,E}$ and
low-wavenumber modes are scarce, we observe large standard deviations
corresponding to strong temporal fluctuations in both $\Xi$ and $Q_{\mathrm{box}}$
(figure~\ref{fig:evol_2d3c}, dashed red curves). Then, as $L$ is
increased, $\langle\Xi\rangle_{t}$ decreases monotonically (and $\langle Q_{\mathrm{box}}\rangle_{t}$
increases monotonically) until $L=128\pi$ and plateaus thereafter
with no significant change at $L=160\pi$. Therefore, this suggests
that $128\pi$ is a reasonably converged value for the box size with
not much to be gained by increasing the box size further to $L=160\pi$.
In the time evolution (not shown for $L=96\pi$ and $L=160\pi$),
we observe that $Q_{\mathrm{box}}$ is well behaved from $L=96\pi$
onwards in the sense that it does not momentarily overshoot to become
negative. However, $\Xi$ still exhibits fluctuations with larger
amplitudes and a higher $\langle\Xi\rangle_{t}$ at $L=96\pi$ and
becomes steady with smaller fluctuations only from $L=128\pi$.

\section{Conclusion}\label{sec:Conclusion}

We introduced a potential vorticity conserving 2D3C ITG model by choosing
an appropriate $k_{\parallel}$ that allowed capturing both zonal-flow-dominated
and high-transport states. Since the growth rate of the system is
positive only up to a certain $k_{\parallel}$, the lower temperature
gradient, $\kappa_{T}=0.4$, determines an upper bound on the $k_{\parallel}$
values that can be used. In addition, the requirement that the basic
mixing length estimate gives a well defined peak, as a condition for
saturation was used to determine an appropriate $k_{\parallel}$,
for which the $\kappa_{T}=2.0$ simulation can actually saturate.
For $k_{\parallel}\le0.03$, a finite mixing length estimate does
not exist and this gives us a lower bound for the possible values
of $k_{\parallel}$. We chose $k_{\parallel}=0.06$ since simulations
at that $k_{\parallel}$ yield a zonal-flow-dominated state for $\kappa_{T}=0.4$
and a high-transport state for $\kappa_{T}=2.0$ without the need
for hypoviscosity. 

Looking at the low-$k$ spectral budgets of the internal energy from
pressure perturbations, parallel energy and drift-wave total energy,
we observe that linear transfer terms between the fields remove energy
from pressure perturbations at large scales and transfer it to parallel
energy and drift-wave total energy via the finite-$k_{\parallel}$
coupling. Then nonlinear transfer to small scales allows the energy
to be dissipated by the hyperviscosity. In other words, the hypoviscosity
in reference~\citealp{Paramasivam_2026} was modeling the low-$k$
inter-field transfer pathway for saturation associated with finite-$k_{\parallel}$
parallel coupling, discussed in subsection~\ref{subsec:Inter-field-transfer},
that we have here explicitly.

Furthermore, it is seen that increasing the box size (decreasing $\Delta k$)
of the 2D3C system allows the high-transport state to reach a well-behaved,
statistically steady saturation of both the zonal kinetic energy fraction
and the heat flux. This is because the inter-field transfer can only
act as an effective large-scale dissipation if sufficiently small
wavenumbers satisfying $k<k_{\parallel}<k_{s,E}$ are available. Therefore,
in practice, a relatively large box size is necessary to retain small
wavenumber dynamics for 2D3C simulations to saturate in the high transport
state. 

Since $k_{\parallel}$ is finite, another interesting direction may
be to relax the adiabatic electron assumption at large spatial scales,
by having a separate ion density ($n$) and vorticity ($\nabla^{2}\phi$)
equations together with the pressure and parallel velocity equations,
resulting in a Hasegawa-Wakatani like system~\citep{Hasegawa_1983,Numata_2007,Gurcan_2022,Guillon_2025}
combined with the ITG system~\citep{Horton_1980,Ivanov_2022,Paramasivam_2026},
with a rather large adiabaticity parameter ($C\propto k^{2}_{\parallel}/\eta_{e\parallel}>1$).
The interesting aspect of the finite adiabaticity parameter is that
the $C(\tau\widetilde{\phi}-\widetilde{n})$ term in the vorticity
equation has a natural hypodiffusive contribution at large scales.
Another possibility is to include a simple Landau damping closure
like that of Hammett and Perkins~\citep{Hammett_1990} in the pressure
equation to introduce low-$k$ damping without substantially increasing
the computational cost.

This paper looked at the transition between ITG turbulence and the
zonal flow dominated quasi-1D regime in 2D3C ITG, with a single parallel
wavenumber. Broadly speaking, the dynamics of such a dimensionality
transition can be studied by considering multiple 2D3C flows, with
different values of $k_{\parallel}$ that are connected to one another~\citep{Biferale_2017}.
Two avenues of study are possible. The first is to identify a few
$k_{\parallel}$ modes important to the dynamics (for example a $k_{\parallel}$
below and a $k_{\parallel}$ above the characteristic $k_{\parallel}$
used in this study) and study if we can recover most of the dynamics
of the 3D system that we are concerned with via a system that couples
these 2D3C systems. Another possibility is to gradually increase the
percentage of parallel Fourier modes~\citep{Biferale_2017} and study
its effects on zonal flow formation, radial fluxes, and nonlinear
thresholds. Since we have shown that the bifurcation between 2D turbulence
and quasi-1D zonal-flow-dominated behavior is already captured by
a PV-conserving 2D3C ITG model with a single $k_{\parallel}$, extending
the model to additional $k_{\parallel}$ modes provides a controlled
way to verify that this bifurcation is preserved as 3D dynamics are
introduced.

\funding{This work has benefited from a grant managed by the Agence Nationale
de la Recherche (ANR), as part of the program ‘Investissements d’Avenir’
under the reference (ANR-18-EURE-0014) and has been carried out within
the framework of the EUROfusion Consortium, funded by the European
Union via the Euratom Research and Training Programme (Grant Agreement
No 101052200 --- EUROfusion) and within the framework of the French
Research Federation for Fusion Studies.}

\data{The simulation scripts used in this study are openly available~\citep{Paramasivam_itg2d3c-flr-fluid_github}
and are archived on Zenodo~\citep{Paramasivam_itg2d3c-flr-fluid_2026}.
Due to file size constraints, the simulation datasets are not hosted
in a public repository, but are available upon reasonable request.}

\ack{During the preparation of this manuscript, the authors used models
from the GPT-6 and Gemini 4 families to support literature discovery,
conceptual refinement of subsection~\ref{subsec:Inter-field-transfer},
and proofreading. The authors reviewed, validated and critically assessed
all AI-assisted outputs and take full responsibility for the content
of the manuscript.}

\appendix

\section{$E_{\parallel}$ spectrum}\label{appsec:EVk}

\begin{figure*}
\begin{centering}
\includegraphics[width=1\textwidth]{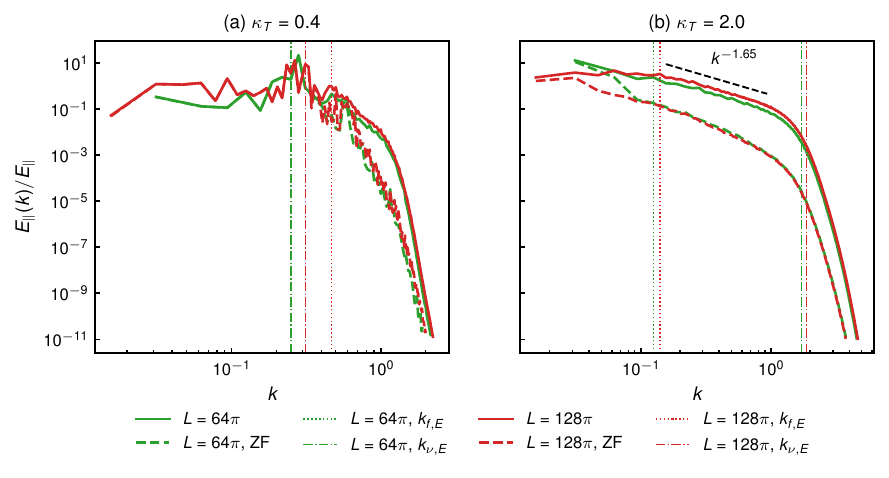}
\par\end{centering}
\centering{}\caption{Parallel energy spectrum normalized by $E_{\parallel}=\sum_{k}E_{\parallel}(k)\Delta k$
for $\kappa_{T}=0.4$ and $\kappa_{T}=2.0$. The dashed lines show
the corresponding zonal parallel energy spectra normalized by $E_{\parallel}$.
(a) The spectrum peaks around $k_{\nu,E}$ and is dominated by the
zonal component at low $k$. (b) At low $k$ the $L=128\pi$ spectrum
has a positive slope whereas the $L=64\pi$ spectrum has a negative
slope. The parallel energy spectrum in the domain $(k_{f,E},0.5k_{\nu,E})$
scales as $E_{\parallel}(k)\sim k^{-1.65}$.}\label{fig:E_parallel_spectrum}
\end{figure*}

The instantaneous parallel energy spectrum, given in equation~\ref{eq:EVk},
averaged over the time domain $\gamma t\in[100,500]$ is shown in
figure~\ref{fig:E_parallel_spectrum}. For $\kappa_{T}=2.0$, we
see that the $L=64\pi$ spectrum has a negative slope at low $k$
as opposed to that of $L=128\pi$ which has a positive slope. The
parallel energy spectrum in the domain $(k_{f,E},0.5k_{\nu,E})$ scales
as $E_{\parallel}(k)\sim k^{-1.65}$ and this is steeper than the
passive scalar scaling of $k^{-1}$.

\section{Spectral fluxes and FLR transfer of $E_{P}$, $E_{\parallel}$ and
$E_{\mathrm{tot}}$}\label{appsec:spectral_fluxes}

\subsection{Spectral flux and FLR transfer of $E_{P}(k,t)$}

The $E_{P}(k,t)$ evolution is given as
\begin{equation}
\partial_{t}E_{P}(k,t)+\partial_{k}\Pi^{(\phi)}_{P}(k,t)+\partial_{k}N^{(\mathrm{FLR})}_{P}(k,t)=f_{P}(k,t)+s_{P}(k,t)-d_{P}(k,t)\,,
\end{equation}

\noindent where the conservative spectral flux of $E_{P}(k,t)$ arising
from the $\mathrm{E}\times\mathrm{B}$ advective nonlinearity is
\begin{equation}
\Pi^{(\phi)}_{P}(k,t)=\Re\left(\sum_{\left|\boldsymbol{q}\right|\le k}P^{*}_{\boldsymbol{q}}\{\phi,P\}_{\boldsymbol{q}}\right)\,,
\end{equation}
the non-conservative spectral transfer arising from the FLR nonlinearity
in the pressure equation is
\begin{equation}
N^{(\mathrm{FLR})}_{P}(k,t)=\Re\left(\sum_{\left|\boldsymbol{q}\right|\le k}\Gamma P^{*}_{\boldsymbol{q}}[\boldsymbol{\nabla}\cdot\{\boldsymbol{\nabla}\phi,P\}]_{\boldsymbol{q}}\right)\,,
\end{equation}
the spectral production of $E_{P}$ is
\begin{equation}
f_{P}(k,t)=\frac{1}{\Delta k}\Re\left(\sum_{k<\left|\boldsymbol{q}\right|\le k+\Delta k}(\kappa_{n}+\kappa_{T})\left(1-\Gamma q^{2}\right)iq_{y}\phi^{*}_{\boldsymbol{q}}P_{\boldsymbol{q}}\right)\,,
\end{equation}
the linear inter-field energy transfer due to parallel coupling is
$s_{P}(k,t)=-\Gamma s^{(P)}_{\parallel}(k,t)$ with $s^{(P)}_{\parallel}(k,t)$
evaluated using the same expression as in equation~\ref{eq:s_parallel_P}
but at a particular time instant $t$. Finally, the spectral hyperviscous
dissipation of $E_{P}$ is
\begin{equation}
d_{P}(k,t)=\frac{1}{\Delta k}\sum_{k<\left|\boldsymbol{q}\right|\le k+\Delta k}\nu q^{6}|P_{q}|^{2}\,.
\end{equation}

\begin{figure*}
\centering{}\includegraphics[width=1\textwidth]{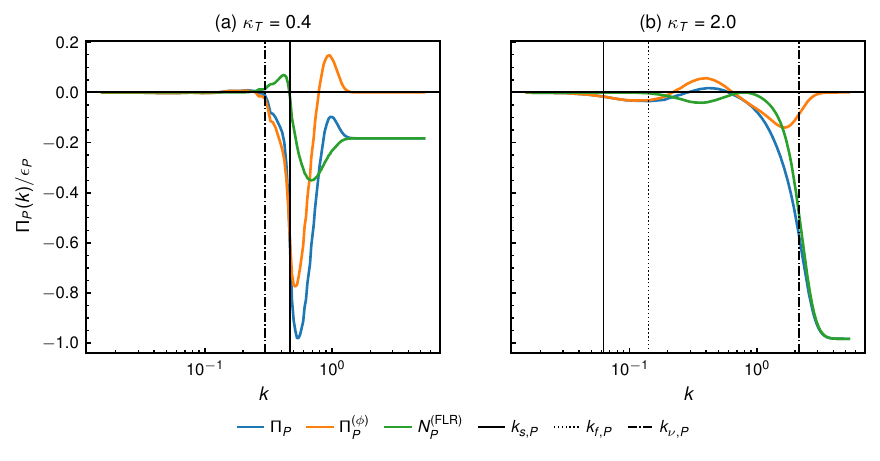}\caption{Total flux $\Pi_{P}(k)=\Pi^{(\phi)}_{P}(k)+N^{(\mathrm{FLR})}_{P}(k)$,
spectral $\mathrm{E}\times\mathrm{B}$ flux $\Pi^{(\phi)}_{P}(k)$,
and FLR transfer term $N^{(\mathrm{FLR})}_{P}(k)$ normalized by the
dissipation $\epsilon_{P}=\sum_{k}d_{P}(k)\Delta k$, for $L=128\pi$
time-averaged over $\gamma t\in[100,500]$. Note that $N^{(\mathrm{FLR})}_{P}(k)$
does not go to zero at large $k$ since it is the non-conservative
contribution. Vertical lines indicate $k_{s,P}$ (solid), $k_{f,P}$
(dotted), and $k_{\nu,P}$ (dash-dotted). (a) For $\kappa_{T}=0.4$,
at small $k$, $\Pi^{(\phi)}_{P}$ is dominant and negative whereas
$N^{(\mathrm{FLR})}_{P}$ is small and positive. (b) For $\kappa_{T}=2.0$,
at low $k$, $\Pi^{(\phi)}_{P}$ is dominant and negative whereas
$N^{(\mathrm{FLR})}_{P}$ is positive and becomes negative at $k\le0.03125$.
}\label{fig:EPk_flux}
\end{figure*}

The instantaneous flux and nonlinear transfer time averaged over $\gamma t\in[100,500]$
are shown in figure~\ref{fig:EPk_flux} for $L=128\pi$. The vertical
lines correspond to $k_{s,P}$, $k_{f,P}$, and $k_{\nu,P}$, which
are the wavenumbers at which $s_{P}(k)$, $f_{P}(k)$, and $d_{P}(k)$
attain their maxima respectively. For $\kappa_{T}=0.4$, the total
flux is mostly negative and is only positive over a narrow wavenumber
domain just below $k_{\nu,P}$, which is lower than $k_{f,P}$. At
small $k$, the total flux is small and negative, and is dominated
by the $\mathrm{E}\times\mathrm{B}$ component whereas the FLR component
is small and positive. Additionally, $N^{(\mathrm{FLR})}_{P}$ does
not go to zero at large $k$ since it is the non-conservative contribution
from the FLR nonlinearity in the pressure equation.

For $\kappa_{T}=2.0$, the total flux is mostly negative except for
a small domain around $k=0.4$. However, $N^{(\mathrm{FLR})}_{P}$
is predominantly negative and goes to a finite value at large $k$.
At small $k$, the total flux is negative, whereas $N^{(\mathrm{FLR})}_{P}$
is small and positive and subsequently small and negative as $k\to0$.

\subsection{Spectral flux of $E_{\parallel}(k)$}

The $E_{\parallel}(k)$ evolution equation is
\begin{equation}
\partial_{t}E_{\parallel}(k,t)+\partial_{k}\Pi_{\parallel}(k,t)=s^{(P)}_{\parallel}(k,t)+s^{(\phi)}_{\parallel}(k,t)-d_{\parallel}(k,t)\,,
\end{equation}

\noindent where the $E_{\parallel}(k)$ flux is
\begin{align}
\Pi_{\parallel}(k,t) & =\Re\left(\sum_{\left|\boldsymbol{q}\right|\le k}v^{*}_{\parallel\boldsymbol{q}}\{\phi,v_{\parallel}\}_{\boldsymbol{q}}\right)\,,
\end{align}

\noindent the inter-field transfer terms ($s^{(P)}_{\parallel}(k,t)$
and $s^{(\phi)}_{\parallel}(k,t)$) are of the same form as in equations~\ref{eq:s_parallel_P}
and~\ref{eq:s_parallel_phi} evaluated, however, at the time instant
$t$. Finally, the spectral hyperviscous dissipation is
\begin{equation}
d_{\parallel}(k,t)=\frac{1}{\Delta k}\sum_{k<\left|\boldsymbol{q}\right|\le k+\Delta k}\nu q^{6}\left|v_{\parallel\boldsymbol{q}}\right|^{2}\,.
\end{equation}

\begin{figure*}
\centering{}\includegraphics[width=1\textwidth]{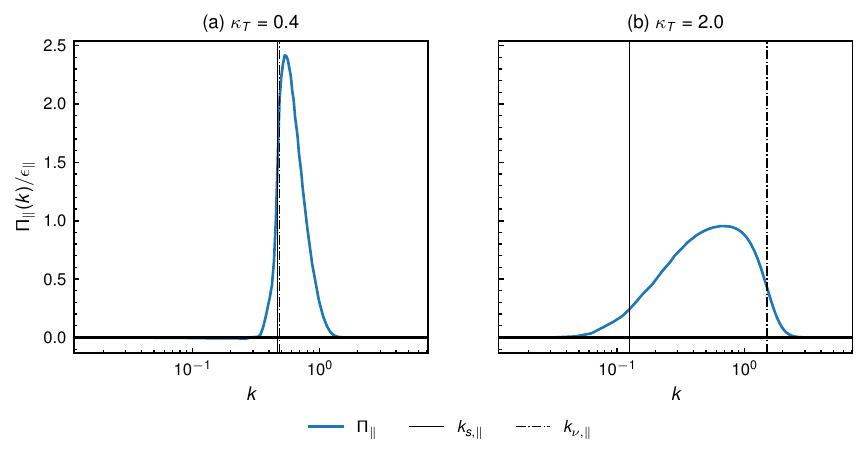}\caption{Spectral flux of parallel energy $\Pi_{\parallel}(k)$ normalized
by the dissipation $\epsilon_{\parallel}=\sum_{k}d_{\parallel}(k)\Delta k$,
for $L=128\pi$ time-averaged over $\gamma t\in[100,500]$. Vertical
lines indicate $k_{s,\parallel}$ (solid) and $k_{\nu,\parallel}$
(dash-dotted). (a) For $\kappa_{T}=0.4$, the flux peaks over a narrow
wavenumber domain and is small and negative below $k\approx0.3$.
(b) For $\kappa_{T}=2.0$, the flux spans a wider wavenumber domain
and is positive for all $k$. }\label{fig:EVk_flux}
\end{figure*}

The instantaneous flux time averaged over $\gamma t\in[100,500]$
is shown in figure~\ref{fig:EVk_flux} for $L=128\pi$. For $\kappa_{T}=0.4$,
the flux is mostly positive except below $k\approx0.3$ where it is
small and negative whereas for $\kappa_{T}=2.0$, the flux is always
positive. The magnitude of the flux is higher in the case of $\kappa_{T}=0.4$
albeit over a narrow $k$ domain.

\subsection{Spectral flux of $E_{\mathrm{tot}}(k)$}

\begin{figure*}
\centering{}\includegraphics[width=1\textwidth]{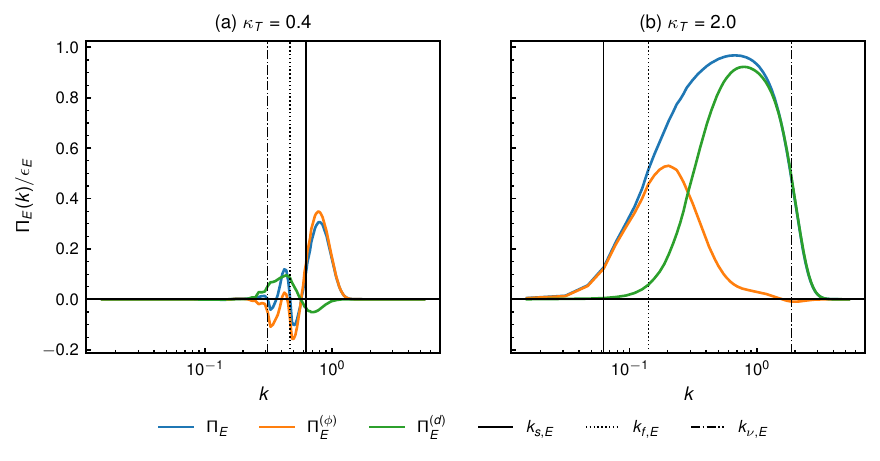}\caption{Total spectral flux $\Pi_{E}(k)$ (blue), $\mathrm{E}\times\mathrm{B}$
component $\Pi^{(\phi)}_{E}$ (orange), and diamagnetic component
$\Pi^{(d)}_{E}$ (green) normalized by the dissipation $\epsilon_{E}=\sum_{k}d_{E}(k)\Delta k$,
for $L=128\pi$ time-averaged over $\gamma t\in[100,500]$. Vertical
lines indicate $k_{s,E}$ (solid), $k_{f,E}$ (dotted), and $k_{\nu,E}$
(dash-dotted). (a) For $\kappa_{T}=0.4$, the fluxes are significant
only within a narrow wavenumber domain. (b) For $\kappa_{T}=2.0$,
the fluxes are positive (including at low $k$) over a wider wavenumber
domain, with only a slight negative dip in $\Pi^{(\phi)}_{E}$ near
$k_{\nu,E}$.}\label{fig:Ek_flux}
\end{figure*}

The expressions for the spectral fluxes, production and dissipation
for $E_{\mathrm{tot}}(k,t)$ are the same as in reference~\citealp{Paramasivam_2026}.
The instantaneous flux time averaged over $\gamma t\in[100,500]$
is shown in figure~\ref{fig:Ek_flux} for $L=128\pi$. For $\kappa_{T}=0.4$,
the fluxes are significant only for a small domain of $k$. In contrast,
for $\kappa_{T}=2.0$, the fluxes are mostly positive except for a
small negative dip in $\Pi^{(\phi)}_{E}$ around $k_{\nu,E}$. Additionally,
they span a wider domain in $k$ resembling the flux of the 2D PV-ITG
model with hypoviscosity shown in reference~\citealp{Paramasivam_2026}
although not negative at low $k$.

\section{Spectral flux and inter-field energy transfer for different box sizes}\label{appsec:Inter-field-transfer-box-size}

\begin{figure*}
\centering{}\includegraphics[width=1\textwidth]{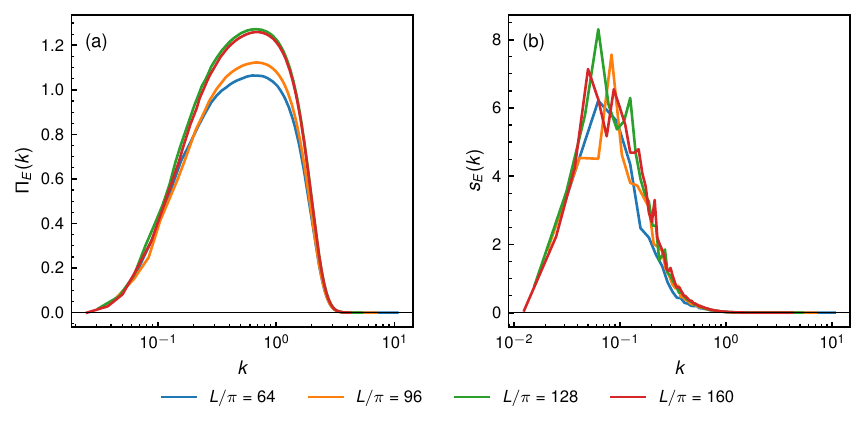}\caption{The flux, $\Pi_{E}(k)$, and the linear inter-field energy transfer
due to parallel coupling, $s_{E}(k)$, in the spectral budget of drift-wave
total energy for different box sizes for $\kappa_{T}=2.0$ obtained
by time averaging over the domain $\gamma t\in[100,500]$. (a) The
fluxes increase in magnitude with $L$ and begin to converge around
$L=128\pi$. Note that there is still a small decrease in the flux
maximum when $L$ is increased to $L=160\pi$. (b) The peaks are around
the same $k_{s,E}$ irrespective of the box size with the value of
the $L=128\pi$ peak being the largest.}\label{fig:sk_comp_boxsize}
\end{figure*}

The spectral flux $\Pi_{E}(k)$ and the linear inter-field energy
transfer term due to parallel coupling $s_{E}(k)$ in the drift-wave
total energy budget are shown in figure~\ref{fig:sk_comp_boxsize}
for $\kappa_{T}=2.0$ across all four box sizes, $L\in\{64\pi,96\pi,128\pi,160\pi\}$.
Both quantities are obtained by time-averaging their corresponding
instantaneous spectra over $\gamma t\in[100,500]$.

In figure~\ref{fig:sk_comp_boxsize}(a), $\Pi_{E}(k)$ remains positive
across all resolved wavenumbers for every box size, increases in magnitude
from $L=64\pi$ to $L=128\pi$, and converges around $L=128\pi$,
with only a very slight decrease in the peak value at $L=160\pi$,
consistent with the convergence of $\langle Q_{\mathrm{box}}\rangle_{t}$
in subsection~\ref{subsec:Effect-of-box-size}. In figure~\ref{fig:sk_comp_boxsize}(b),
$s_{E}(k)$ peaks around the same characteristic wavenumber $k_{s,E}$
irrespective of box size, with the $L=128\pi$ simulation exhibiting
the largest peak. Note that for $L=64\pi$, only a single resolved
wavenumber lies below the peak of $s_{E}(k)$, which explains why
the low-$k$ inter-field transfer channel does not cleanly facilitate
saturation at this box size.

Some of the spikiness observed in $s_{E}(k)$ (as well as in $f_{E}(k)$,
not shown here) at low wavenumbers is a discretization artifact~\citep{Eswaran_1988}.
On a Cartesian Fourier grid with spacing $\Delta k$, the number of
modes within a circular shell of radius $k$ and width $\Delta k$
fluctuates irregularly from shell to shell relative to the smooth
expectation proportional to the shell area. However, these relative
fluctuations become negligible at higher $k$ or finer wavenumber
spacing $\Delta k$ since the number of modes per shell scales as
$N(k)\propto k/\Delta k$. We nevertheless retain the raw shell sums
(without mode-count weighting) so that discrete spectral conservation
is preserved.

\bibliographystyle{iopart-num}
\bibliography{references}

\end{document}